\documentclass[a4paper,fleqn]{cas-dc}

\usepackage[numbers]{natbib}

\usepackage[ruled,vlined,linesnumbered]{algorithm2e}
\newdefinition{definition}{Definition}

\newproof{proof}{Proof}
\usepackage{subcaption}

\def\tsc#1{\csdef{#1}{\textsc{\lowercase{#1}}\xspace}}
\tsc{WGM}
\tsc{QE}
\tsc{EP}
\tsc{PMS}
\tsc{BEC}
\tsc{DE}

\begin{document}
\let\WriteBookmarks\relax
\def\floatpagepagefraction{1}
\def\textpagefraction{.001}
\shorttitle{Column-Paired Quantization for Constant Matrix Multiplication}
\shortauthors{E. Bilgili et~al.}

\title [mode = title]{Compression of Constant Matrix Multiplication with Column-Paired Common Subexpression-based Quantization}




\author[1]{Emre Bilgili}[orcid=0000-0003-2341-5180]
\cormark[1]
\ead{emre.bilgili@bogazici.edu.tr}

\author[1]{Arda Yurdakul}[orcid=0000-0001-7132-0042]

\address[1]{Computer Engineering Department, Boğaziçi University, 34342 , Istanbul, Türkiye}

\cortext[cor1]{Corresponding author.}

\nonumnote{This research did not receive any specific grant from funding agencies in the public, commercial, or not-for-profit sectors. The first author was supported by the Scientific and Technological Research Council of Türkiye (TÜBİTAK) [2211-A National PhD Scholarship Programme]. The funding source had no involvement in the study design; in the collection, analysis, and interpretation of data; in the writing of the report; or in the decision to submit the article for publication.}

\begin{abstract}
Post-Training Quantization (PTQ) is widely used to reduce the memory and latency cost of Artificial Intelligence (AI) applications. A common approach is to define a target datatype and quantize the parameters to the target value range. The compression ratio of the model is determined by the selected datatype and cannot be tuned. In this study, a Common Subexpression Elimination (CSE)-based codebook-style quantization method is proposed for the matrix multiplication layers of a model. The constant matrices are quantized to increase the number of common subexpressions, thereby improving the compression ratio. Codebook style allows tuning the compression ratio via two parameters. It offers flexible datatype selection, from unconventional to conventional, for the quantized form. The proposed method achieves similar accuracy compared to Int8 and one of the state-of-the-art data types, NF4, in classification models. But it yields a Mean-Squared Error (MSE) that is $3\times$ lower and a Peak Signal-to-Noise Ratio (PSNR) that is $4\times$ higher compared to NF4 for time prediction and image restoration models at similar compression ratios. It also achieves a 77\%--87\% compression ratio for a 32-bit-trained baseline model with less than 1\% accuracy loss in the same experiments.



\end{abstract}




\maketitle


\section{Introduction}

Artificial Intelligence (AI) applications consume an enormous amount of energy from training to inference. The green AI has emerged due to the resulting damage to the environment. Many methods have already been researched and implemented to make AI applications environmentally sustainable \cite{10637271, rajput2024benchmarking}. For example, shrinking model sizes, utilizing low-bit data types, and leveraging existing trained models as a guide are some of the methods employed to reduce energy consumption \cite{10.3389/frobt.2025.1518965}. Quantization and compression play a crucial role in green AI studies \cite{tabbakh2024towards, li2023model}.

Quantization is one of the key approaches for reducing the size, computation, and energy costs of AI applications. It reduces the bitwidth of the weights and activation values. The studies aim to maintain an acceptable accuracy while shrinking the data type \cite{10.1145/3776588, NEURIPS2020_86c51678, NEURIPS2021_1371bcce}. They are grouped under two topics: Post-Training Quantization (PTQ) and Quantization-Aware Training (QAT). Although PTQ reduces accuracy more than QAT in many cases, it remains a valuable option because its computational cost is relatively lower \cite{10.1145/3746709.3746773}. Preparing and deploying a large number of models amplifies the importance of cost reduction \cite{10.1145/3630106.3658542}.

The Common Subexpression Elimination (CSE) technique is used by compilers to reduce computational cost. The idea behind it is to reuse the intermediate representations \cite{11044077}. Redundant operations are eliminated to reduce program code size and speed up execution. Inference is a series of mathematical operations that can exploit the concept of CSE \cite{9460587}. The models are usually trained with 32-bit and 64-bit floating-point values. Duplicate parameters occur with low probability within those value ranges. However, quantization increases the likelihood of parameter duplication. A common subexpression search method can be applied to the quantized matrices \cite{li2020deep}.

CSE produces an operation graph that shows the order of calculations for the intermediate representations and final results. Quantization is applied before CSE to improve efficiency, as it generates a set of potential CSE graphs to construct \cite{KUMAR2021107793, bose2021area}. Then, a search is performed to explore the most efficient graph \cite{soni2025design}. As long as the models grow, running extensive search algorithms becomes infeasible \cite{10444871}. For this reason, heuristic algorithms are developed to explore a valuable solution in minimal search time. The matrices are sliced into regions to shrink the search space \cite{villarroya2023survey, lee2023julia}. In a region, the maximum size of common subexpressions is limited to narrow the possibilities \cite{7403944}. In this way, the search time is shortened. The efficiency of quantization and CSE derives from how they are applied to the matrices. A well-connected combination leads to fewer reductions in the accuracy and maximized compression \cite{10179255}.

In this study, a CSE-aware quantization approach, namely AxRy, is developed to prevent underutilization for matrix multiplication layers in the models. It achieves compression by representing each matrix entry in exactly one two-term common subexpression and limiting the total number of two-term common subexpressions. Minimal degradation in the accuracy of non-quantized models is established by incorporating CSE and codebook quantization. A codebook holds the CSE-quantized values, which can be implemented by conventional or unconventional native datatypes available on the target hardware.

AxRy compresses matrices as a result of the quantization and CSE. The compression ratio is adjusted by two parameters, which can also be used to tune the accuracy of the matrix multiplication. Depending on the requirements of the application, the user can trade off between compression and accuracy. The proposed method is compared with the 8-bit Int8 and 4-bit NF4 datatypes \cite{dettmers2022llmint8}. It achieves similar accuracy to NF4 across the classification models but outperforms NF4 in the prediction and restoration models at similar compression rates. In addition, Int8 and NF4 produce a single compression ratio, whereas the proposed method allows adjustment of the compression ratio. Moreover, AxRy does not restrict the datatype of the parameters, enabling flexible hardware deployment. The type can be selected from any available datatype. The details are explained in the Sections \ref{sec:method} and \ref{sec:experiments}.

The rest of the paper is organized as follows. The utilized ideas are explained and sampled in Section \ref{sec:related_work}. The proposed method is explained and discussed in Section \ref{sec:method}. The Experiments are explained and commented on in Section \ref{sec:experiments}. The study is concluded in Section \ref{sec:conclusion}.

\section{Related Work}
\label{sec:related_work}

\subsection{Quantization}

Quantization is one of the common operations to reduce the cost of Deep Learning applications in terms of power consumption, latency, and storage size \cite{9320571}. It refers to mapping the number set of the weights to a narrower number set \cite{cortney2024survey}. The data type of the model may be converted to a lower-precision data type. The aim is to shrink the model size, which reduces the storage size, latency, and power consumption in some cases. Accuracy is affected by the precision change \cite{gholami2022survey}. Depending on the model, precision reduction is tolerable \cite{10284551}. So, a bit size is selected by considering the requested accuracy and other parameters such as storage size, latency, and power consumption. Quantization can be discussed in terms of the quantization stage, mapping function, and hardware deployment properties.

\subsubsection{Quantization Stage}

Quantization is performed during training, which is called QAT, or after training, which is called PTQ. The training process is modified to train weights with the target data type in QAT \cite{nagel2022overcoming}. Quantized weights help to shrink the accuracy loss caused by low precision. In addition, the gradient vectors are quantized to reduce the power consumption of the training process \cite{NEURIPS2020_20b5e1cf}. On the other hand, the weights are trained with 32-bit and 64-bit floating points in PTQ. The weights are quantized to the target data type after training \cite{hubara2021accurate}. PTQ produces a result in a shorter time but with more sacrifice in accuracy. QAT increases computational complexity but provides higher accuracy than PTQ with the same data type in most cases \cite{10.1145/3776759.3776826}. In some models, PTQ provides similar accuracy to the original weights with an 8-bit data type, while QAT provides similar accuracy with a 4-bit data type \cite{hasan2024optimizing}.

\subsubsection{Mapping}

Mapping functions are constructed on a group of properties, and all aim to maintain accuracy with the lowest possible reduction \cite{liang2021pruning}. The value range of the weights is scaled into the value range of the target data type using a linear or nonlinear function. The linear function may be shifted depending on the positive and negative maximum values, or the positive and negative sides are scaled with different linear functions \cite{rokh2022comprehensive}. Besides, some intervals in the value range may affect accuracy more than others. Those intervals can be mapped to wider regions, and the remaining intervals can be mapped to narrower regions with a nonlinear function \cite{cai2018deep}.
    
The target data type defines the possible value range and distribution for the weights. Although the weights are trained with 32-bit floating points, the weights usually occur in a small value range \cite{yu20248}. The data distribution differs from application field to model type. Custom data types are constructed to provide more precision and accuracy for this narrow range. Some of them aim to present a wider value range, while others provide more precision for the values around zero \cite{rouhani2023microscaling}. The best-fitting data type is searched to keep the accuracy loss as minimal as possible.

    
Some layers or neurons play a more critical role in the accuracy in some cases. For this reason, those critical places and their activations may be implemented with larger data types \cite{lin2024awq}. The implementation is updated with data type conversions across those layers. Although data type conversion adds a computation overhead, it is preferred to reduce accuracy loss. Using small data types for less important layers still benefits in terms of latency and memory size \cite{10509805}.

\subsubsection{Hardware}

The deployed hardware performs inference with its computational units. It forms the main bottleneck in realizing the benefits of quantization. If the quantized data type does not exist on the hardware, the weights need to be converted to a data type that exists on the hardware. For this reason, some data types may not improve latency and power consumption \cite{hashemi2017understanding}. Activation data type should also be considered in terms of latency, power consumption, and memory. Larger data types may provide higher accuracy, but they consume more resources. Reducing the bit size by selecting a small data type reduces the storage size and memory usage \cite{stock2019and}. In addition, eliminating a subset of values in the target data type may create more duplicated values for further reuse \cite{10508920}.

\subsubsection{Codebook}

Codebook quantization is a quantization type that constructs an intermediate representation for a given data \cite{wu2019vector}. A codebook is usually generated using a clustering method applied to the data. The data is mapped to the cluster centers to create codewords. The data entries are replaced with indicators for the codewords. The data is encoded, and the data size is reduced if the indicators consist of fewer bits than the original data type. The data must be decoded for use in an application \cite{kumar2016vector}.

Encoding-decoding mechanism can be applied to both scalar values and higher dimensional vectors \cite{snyder2026hyperspace}. The success ratio of the quantization is typically measured by the Mean Squared Error (MSE). The success rate, compression size, and codebook generation time are studied to be improved. Clustering methods, evolutionary algorithms, and neural network-based approaches are examples of techniques that are utilized to construct quantization codebooks \cite{zheng2023online, CAMACHOGONZALEZ2025125512, 8683778}.

\subsection{Common Subexpression Elimination}

The Common Subexpression Elimination (CSE) is a term that refers to the removal of redundant operations. The duplicated operations, which are guaranteed to produce the same result, are eliminated to reduce the operation cost. The result of a subexpression is calculated once and reused for the subsequent occurrences \cite{liacha2020radix}. The compilers search for common subexpressions in the intermediate representations in the code. They aim to maximize the number of common subexpressions \cite{monniaux2021simple}. Also, the algorithm procedures and data presentations are rearranged by developers to maximize common operations. The code size is reduced, and the execution is sped up by eliminating redundant operations \cite{roy2020triangular}. If the application is deployed on customizable hardware, the area and power consumption are minimized \cite{9785304}.
 
Constant Matrix Multiplication (CMM) is one area that can utilize CSE. For example, binary matrices are used for Advanced Encryption Standard (AES) in  \cite{hsiao2006memory} and \cite{wu2013improving}. Since the values are in the 0-1 set, multiplication is not required. The common subexpressions are searched in the equations of the result vector elements. If a group of elements in the same columns occurs in multiple rows, they are replaced with additional indicators. The matrices are extended to include the indicators. The resulting matrices are analyzed in terms of gate delay and area. The results show that implementation with CSE reduces area and delay by up to 30\% for the chosen matrices.
 
Canonical Signed Digit (CSD) representation is applied on the matrix elements to replace the integer multiplication with a series of additions and subtractions in \cite{hardieck2018constant}. The equations for the result vector elements, which are integers, are rewritten with the CSDs. A layer-wise depth-first search algorithm is applied to the equations. The CSDs form the first layer. Each consecutive layer combines some of the expressions from the previous layer. A result vector element is produced at the last layer. Three-operand adders and subtractors are used to build the adder tree. The Field-Programmable Gate Array (FPGA) synthesis results show a reduction in resource usage and an increase in throughput. The search algorithm is applied to a CNN model in \cite{tridgell2019unrolling}. The model is quantized to the fixed-point datatype to maintain accuracy. The results show that the CSE can be utilized in FPGA implementation to reduce resource consumption and increase frames per second.

A CNN model is constructed and retrained for 16-bit quantization in \cite{kavvousanos2023regularization}. Some values in the 16-bit range are not used to increase the number of common subexpressions. The values are split into 4-bit values and processed in the proposed common subexpression units. The results show an important reduction in the filters and fully connected layers in terms of area, delay, and power consumption.

\subsection{Matrix Compression Formats}

Pruning produces sparse matrices. Ignoring zeros during inference reduces the computational complexity. The matrix compression formats are used to eliminate operations with zero elements \cite{gao2023systematic}. Those formats usually compress non-zero elements into several one-dimensional arrays. Indicator arrays are used to realize the row and column indices of the elements. Processing the arrays performs matrix multiplication without data loss. Decompression to the two-dimensional form is not required. The storage size and latency are reduced as zero elements are not recorded and processed \cite{qin2021extending}.

The Compressed Sparse Row (CSR), Compressed Sparse Column (CSC), and Common Coordinate (COO) formats compress the matrix into three arrays named row, column, and data arrays \cite{langr2015evaluation}. Those formats do not prioritize any area or data balance in the matrix. They are generalized for all sparse matrices regardless of zero-element distribution.

Extended versions of those formats are produced for two main reasons. The first reason is utilizing parallel processing. The formats are manipulated to fit on multi-core hardware. For example, CSR2 format divides the one-dimensional arrays into a set of equal-sized blocks \cite{bian2021simple}. Each block is processed by a different core to accelerate the multiplication. Slicing the main arrays into blocks requires adding several indicator arrays to the format, but the resulting size overhead is negligible compared to the gain in speed. VCSR format is built on the CSR2 format for GPUs \cite{karimi2022vcsr}. The rows are reordered to fit the same number of rows in each block. Zero elements are appended to the shorter rows in a block to make the rows the same length. The elements in each row are reordered to improve data access. The results show an 8\% improvement in terms of latency compared to the prior method HOLA \cite{steinberger2017globally}.

The second reason for extending existing matrix compression formats is to utilize local or global data duplications. Some complex formats are constructed on CSR and other basic formats to increase the compression ratio through duplicated data. For example, CSX format focuses on consecutively repeated elements in each row \cite{kourtis2011csx}. It compresses those groups with run-length encoding. Each group is shown with a few indicator elements. Blocked Compressed Common Coordinate format divides the original matrix into equal rectangles \cite{zhang2016cross}. The blocks are marked with indicators, but the blocks containing only zero elements do not receive an indicator. So, empty blocks are not recorded. The inside of a block can be shown in the COO or CSR format. CSE idea and a matrix compression format are combined in \cite{10285457}. Two-element common subexpressions are searched in the columns of the quantized matrices. The CSR format is extended to record the explored subexpressions. They are written into four auxiliary arrays to be processed. The constructed compression format reduces the storage size compared to the CSR format with the help of CSE. Processing auxiliary arrays to perform matrix multiplication reduces the latency compared to the CSR. Performance depends on the number of explored subexpressions.

\section{The Proposed Method}
\label{sec:method}

\begin{figure}
	\centering
	\includegraphics{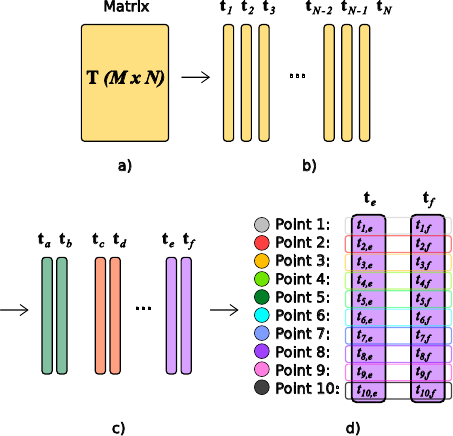}
	\caption{The initialization of the proposed method: a) Matrix multiplication layer weight extraction. b) Picking a matrix. c) Dividing the matrix into column vectors. d) Pairing the column vectors. e) Pairing the elements in a column pair.}
	\label{fig:method1}
\end{figure}

The method for obtaining a matrix quantized in AxRy format consists of the Initialization, Clustering, Mapping and Quantization phases. The algorithm is presented in Algorithm \ref{alg:matrix_quantization}, and explained with a running toy example. Definitions, formulas, and algorithms are introduced through the explanation. The Initialization phase is exemplified in Figure \ref{fig:method1}.

\begin{algorithm*}[htbp]
	
	\SetKwData{QuantizedMatrix}{quantizedMatrix}
	\SetKwFunction{EmptyCopy}{EmptyCopy}
	\SetKwData{QuantizedColumnPairs}{quantizedColumnPairs}
	\SetKwFunction{EmptyMatrix}{EmptyMatrix}
	\SetKwData{ColumnList}{columnList}
	\SetKwFunction{MatrixPartition}{MatrixPartition}
	\SetKwData{ColumnPairs}{columnPairs}
	\SetKwFunction{PairColumns}{PairColumns}
	\SetKwData{ElementPairs}{elementPairs}
	\SetKwFunction{PairElements}{PairElements}
	\SetKwData{AngleList}{angleList}
	\SetKwData{RadiusList}{radiusList}
	\SetKwFunction{PolarTransform}{PolarTransform}
	\SetKwData{AngleClusters}{angleClusters}
	\SetKwData{RadiusClusters}{radiusClusters}
	\SetKwFunction{Clustering}{Clustering}
	\SetKwData{AngleCenters}{angleCenters}
	\SetKwData{RadiusCenters}{radiusCenters}
	\SetKwFunction{ClusterCenters}{Centers}
	\SetKwData{QuantizedAngles}{quantizedAngles}
	\SetKwFunction{AngleQuantization}{AngleQuantization}
	\SetKwData{QuantizedRadii}{quantizedRadii}
	\SetKwFunction{RadiusQuantization}{RadiusQuantization}
	\SetKwData{QuantizedElementPairs}{quantizedElementPairs}
	\SetKwFunction{Reconstruction}{Reconstruction}
	\SetKwData{ColumnPairList}{columnPairList}
	\SetKwFunction{SelectColumPairs}{SelectColumPairs}
	\SetKwFunction{Update}{Update}
	
	\KwIn{Matrix $\mathbf{T}$, $c^A$, $c^R$.} 
	
	\KwOut{Quantized Matrix.}
	
	\QuantizedMatrix $\leftarrow$ \EmptyCopy{$\mathbf{T}$}
	
	\QuantizedColumnPairs $\leftarrow$ \EmptyMatrix{$N, N$}
	
	\tcp{Initialization Phase.}
	
	\ColumnList $\leftarrow$ \MatrixPartition{$\mathbf{T}$}\label{line:column_list}
		
	\For{$k\leftarrow 0$ \KwTo$N - 1$}{
		
		\For{$l\leftarrow k + 1$ \KwTo$N$}{
		
			\ElementPairs $\leftarrow$ \PairElements{\ColumnList$[k]$, \ColumnList$[l]$}\label{line:element_pairs}
			
			\tcp{Clustering Phase.}
			
			\AngleList, \RadiusList $\leftarrow$ \PolarTransform{\ElementPairs}\label{line:angle_radius_lists}
			
			\AngleClusters $\leftarrow$ \Clustering{\AngleList, $c^A$}\label{line:angle_cluster}
			
			\RadiusClusters $\leftarrow$ \Clustering{\RadiusList, $c^R$}\label{line:radius_cluster}
			
			\AngleCenters $\leftarrow$ \ClusterCenters{\AngleClusters}\label{line:angle_center}
			
			\RadiusCenters $\leftarrow$ \ClusterCenters{\RadiusClusters}\label{line:radius_center}
			
			\tcp{Mapping Phase.}
			
			\QuantizedAngles $\leftarrow$ \AngleQuantization{\AngleList, \AngleCenters}\label{line:quantize_angle}
			
			\QuantizedRadii $\leftarrow$ \RadiusQuantization{\RadiusList, \RadiusCenters}\label{line:quantize_radius}
			
			\QuantizedElementPairs $\leftarrow$ \Reconstruction{\QuantizedAngles, \QuantizedRadii}\label{line:quantize_element_pairs}
			
			\QuantizedColumnPairs$[k][l]$ $\leftarrow$ \QuantizedElementPairs
			
		}

	}
	
	\tcp{Quantization Phase.}
	
	\ColumnPairList $\leftarrow$ \SelectColumPairs{\QuantizedColumnPairs, $\mathbf{T}$}\label{line:selection}
	
	\Update{\ColumnPairList, \QuantizedMatrix}\label{line:update}
	
	\KwRet{\QuantizedMatrix}
	
	\caption{Matrix Quantization Pseudocode.}
	\label{alg:matrix_quantization}
\end{algorithm*}

Let $\mathbf{T}$ be an $M \times N$ matrix, where $M$ is the row number and $N$ is the column number (Figure\hyperref[fig:method1]{~\ref*{fig:method1}(a)}). Let $\mathbf{t}_j$ be the $j^{th}$ column in $\mathbf{T}$  (Figure\hyperref[fig:method1]{~\ref*{fig:method1}(b)}, line \ref{line:column_list} of Algorithm \ref{alg:matrix_quantization}).

The Initialization phase consists of two steps. In the first step, a set of column pairs is formed. In the second step, an element pair set is prepared for each column pair. Their definitions are given as follows:

\begin{definition}
	A \textit{column pair} is defined as the matching of two different column vectors, $(\mathbf{t}_k, \mathbf{t}_l)$ of $\mathbf{T}$, where $k$ and $l$ indicate the column indices (Figure\hyperref[fig:method1]{~\ref*{fig:method1}(c)}). 	
\end{definition}

Note that $\mathbf{T}$ contains $\frac{N(N-1)}{2}$ column pairs. Among them, only $\frac{N}{2}$ column pairs must be picked to cover the matrix $\mathbf{T}$.

\begin{definition}
	The elements in the same row of a column pair are defined as an \textit{element pair}. It is indicated with $(t_{i, k}, t_{i, l})$, where $k$ and $l$ indicate the column indices and $i$ indicates the row index.
\end{definition}

A column pair contains $M$ element pairs, where $M=10$ in the toy example (Figure\hyperref[fig:method1]{~\ref*{fig:method1}(d)}, line \ref{line:element_pairs} of Algorithm \ref{alg:matrix_quantization}). The element pairs of $(\mathbf{t}_e, \mathbf{t}_f)$ are labeled as colored points from 1 to 10.

\begin{figure*}
	\centering
	\includegraphics[width=0.975\textwidth]{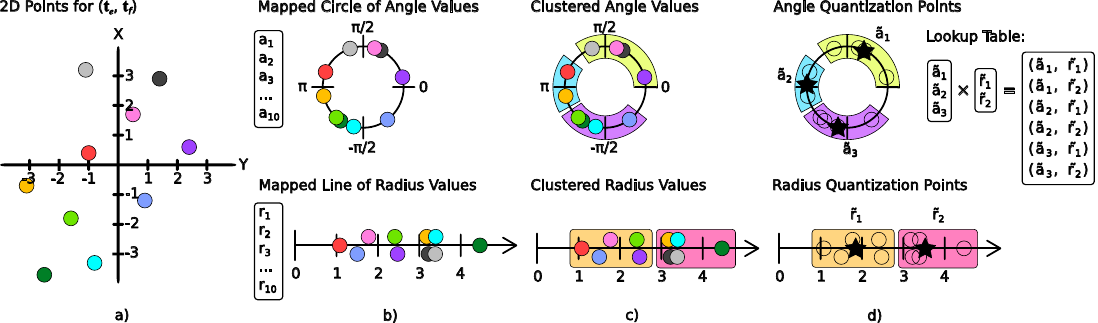}
	\caption{The clustering and mapping procedure in a column pair: a) 2-dimensional point construction. b) Extracting angle and radius values. c) Clustering the angle and radius values for given cluster numbers. d) Calculating the cluster centers.}
	\label{fig:method2}
\end{figure*}

The Clustering phase is performed separately for each column pair. Its explanation is illustrated on a single column pair $(\mathbf{t}_e, \mathbf{t}_f)$ using Figure \ref{fig:method2} since the procedure is the same for all column pairs.
The Clustering phase consists of three steps. In the first step, angle and radius values of the element pairs are calculated and listed. In the second step, the angle and radius lists are partitioned into clusters. In the third step, cluster centers are calculated.

Let an element pair $(t_{i, k}, t_{i, l})$ be a two-dimensional Cartesian coordinate, where $t_{i, k}$ is the X-axis value and $t_{i, l}$ is the Y-axis value. 
\begin{definition}
	 \textit{Polar coordinates of an element pair}, $(t_{i, k}, t_{i, l})$ is defined as $(a_i, r_i)$, which are calculated as follows:
	\begin{equation}
		a_i = 
		\begin{cases}
			\arctan(\frac{t_{i, l}}{t_{i, k}}), & t_{i, k} > 0,\\
			\arctan(\frac{t_{i, l}}{t_{i, k}}) + \pi, & t_{i, k} < 0, \quad t_{i, l} \ge 0\\
			\arctan(\frac{t_{i, l}}{t_{i, k}}) - \pi, & t_{i, k} < 0, \quad t_{i, l} < 0\\
			\frac{\pi}{2}, & t_{i, k} = 0, \quad t_{i, l} > 0\\
			-\frac{\pi}{2}, & t_{i, k} = 0, \quad t_{i, l} < 0\\
		\end{cases}
	\end{equation}
	and
	\begin{equation}
		r_i = \sqrt{t_{i, k}^2 + t_{i, l}^2}.
	\end{equation}
\end{definition}

A column pair contains $M$ element pairs meaning that there are $M$ angles and $M$ radii (Figure\hyperref[fig:method2]{~\ref*{fig:method2}(a)}).
\begin{definition}
	The \textit{angle list} and \textit{radius list} of the matrix $\mathbf{T}$ are defined as $A$ and $R$, respectively. For each column pair $(\mathbf{t}_k, \mathbf{t}_l)$, its angle list and radius list,  $A_{k, l}$ and $R_{k, l}$, contain all $M$ angles and $M$ radii, respectively (line \ref{line:angle_radius_lists} of Algorithm \ref{alg:matrix_quantization}). The angle list is a unit circle. The radius list is a line which is bounded by with maximum and minimum positive values that appear in the list. 
\end{definition}

In Figure\hyperref[fig:method2]{~\ref*{fig:method2}(b)} $A_{e, f}$ and $R_{e, f}$ are shown for the element pairs of Figure\hyperref[fig:method2]{~\ref*{fig:method2}(a)}. The angle and radius lists are separately clustered as shown in  Figure\hyperref[fig:method2]{~\ref*{fig:method2}(c)} and lines \ref{line:angle_cluster} and \ref{line:radius_cluster} of Algorithm \ref{alg:matrix_quantization}. Note that the numbers of clusters in the $A_{k, l}$ and $R_{k, l}$ lists have to be provided as constant inputs, $c^A$ and $c^R$ to Algorithm \ref{alg:matrix_quantization}. In Figure\hyperref[fig:method2]{~\ref*{fig:method2}(c)}, these numbers are given as (3, 2) for $(c^A, c^R)$. A column pair is represented with a lookup table constructed by $c^A + c^R$ elements as shown in Figure\hyperref[fig:method2]{~\ref*{fig:method2}(d)}.

\begin{definition}
	The \textit{set of centers} for the clusters over $A$ and $R$ are defined as $C_{k, l}^A$ and $C_{k, l}^R$. Then, $\tilde{a}_n$ and $\tilde{r}_m$ represent a center in $C_{k, l}^A$ and $C_{k, l}^R$, respectively (lines \ref{line:angle_center} and \ref{line:radius_center} of Algorithm \ref{alg:matrix_quantization}).
	
		The \textit{set of centers} for the clusters over $A_{k, l}$ and $R_{k, l}$ are defined as $C_{k, l}^A$ and $C_{k, l}^R$. Then, $\tilde{a}_n$ and $\tilde{r}_m$ represent a center in $C_{k, l}^A$ and $C_{k, l}^R$, respectively (lines \ref{line:angle_center} and \ref{line:radius_center} of Algorithm \ref{alg:matrix_quantization}). Note that the sizes of $C_{k, l}^A$ and $C_{k, l}^R$ are equal to $c^A$ and $c^R$, respectively.
%
\end{definition}

\begin{figure}
	\centering
	\includegraphics{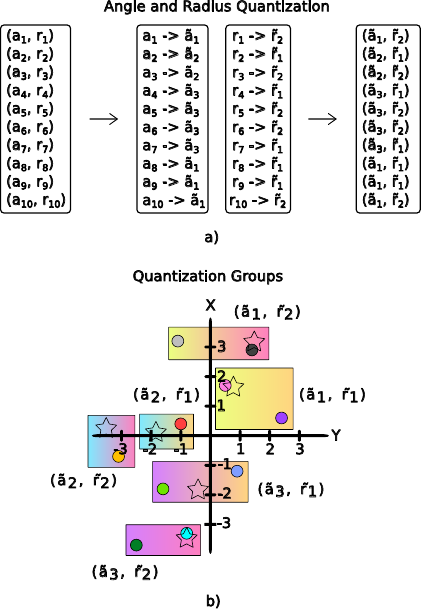}
	\caption{The quantization of the matrix elements: a) Angle and radius quantization. b) Quantization of the points.}
	\label{fig:method3}
\end{figure}

In Figure\hyperref[fig:method2]{~\ref*{fig:method2}(d)}, the cluster centers are identified with black stars.
They are used to quantize every point in Figure\hyperref[fig:method2]{~\ref*{fig:method2}(a)} in the Mapping phase, which is a single step: Each element in its polar form, $(a_i, r_i)$, is replaced with its corresponding cluster centers, $\tilde{a}_n \in C_{k, l}^A$ and $\tilde{r}_m \in C_{k, l}^R$ (Figure\hyperref[fig:method3]{~\ref*{fig:method3}(a)}, lines \ref{line:quantize_angle} and \ref{line:quantize_radius} of Algorithm \ref{alg:matrix_quantization}). Note that the procedure forms a codebook, which has to be converted back to Cartesian coordinates to be used in matrix multiplication as shown in Figure\hyperref[fig:method3]{~\ref*{fig:method3}(b)} and line \ref{line:quantize_element_pairs} of Algorithm \ref{alg:matrix_quantization}. In this figure, the quantization coordinates are demonstrated with empty stars. The rectangles are filled with gradient colours. The left edge colour is the same as the angle cluster colour, and the right colour is the same as the radius cluster colour.

The Quantization Phase consists of column pair selection and replacement steps. Algorithm \ref{alg:matrix_quantization} quantizes all column pairs, but $\frac{N}{2}$ of them have to be selected to exactly cover $\mathbf{T}$. Then, the algorithm ends by representing matrix $\mathbf{T}$ with the selected column pairs (line \ref{line:update} of Algorithm \ref{alg:matrix_quantization}).

\subsection{Implementation Details}

For the clustering in lines \ref{line:angle_cluster} and \ref{line:radius_cluster} of Algorithm \ref{alg:matrix_quantization}, the K-Means algorithm is used \cite{mcqueen1967some}, as exact solutions can be obtained in polynomial time on one-dimensional data \cite{gronlund2017fast} and ring data \cite{9423626}. 

The column pair selection function at line \ref{line:selection} of Algorithm \ref{alg:matrix_quantization} is implemented as a greedy algorithm, which is presented in Algorithm \ref{alg:pair_selection}.
\begin{algorithm*}[htbp]
	
	\SetKwData{QuantizedColumnPairs}{quantizedColumnPairs}
	
	\SetKwData{ColumnPairList}{columnPairList}
	\SetKwFunction{EmptyList}{EmptyList}
	\SetKwData{Q}{$\mathbf{Q}$}
	\SetKwFunction{EmptyMatrix}{EmptyMatrix}
	\SetKwFunction{CalculateQ}{CalculateQ}
	
	\SetKwFunction{IndexMinimum}{IndexMinimum}
	\SetKwFunction{Append}{append}
	\SetKwFunction{Clear}{clear}

	\SetKwData{ColumnList}{columnList}
	\SetKwFunction{MatrixPartition}{MatrixPartition}
	\SetKwData{ColumnPairs}{columnPairs}
	\SetKwFunction{PairColumns}{PairColumns}
	\SetKwData{ElementPairs}{elementPairs}
	\SetKwFunction{PairElements}{PairElements}
	\SetKwData{AngleList}{angleList}
	\SetKwData{RadiusList}{radiusList}
	\SetKwFunction{PolarTransform}{PolarTransform}
	\SetKwData{AngleClusters}{angleClusters}
	\SetKwData{RadiusClusters}{radiusClusters}
	\SetKwFunction{Clustering}{Clustering}
	\SetKwData{AngleCenters}{angleCenters}
	\SetKwData{RadiusCenters}{radiusCenters}
	\SetKwFunction{ClusterCenters}{Centers}
	\SetKwData{QuantizedAngles}{quantizedAngles}
	\SetKwFunction{AngleQuantization}{AngleQuantization}
	\SetKwData{QuantizedRadii}{quantizedRadii}
	\SetKwFunction{RadiusQuantization}{RadiusQuantization}
	\SetKwData{QuantizedElementPairs}{quantizedElementPairs}
	\SetKwFunction{Reconstruction}{Reconstruction}
	\SetKwData{ColumnPairList}{columnPairList}
	\SetKwFunction{SelectColumPairs}{SelectColumPairs}
	\SetKwFunction{Update}{Update}
	
	\KwIn{Matrix $\mathbf{T}$, \QuantizedColumnPairs.}
	
	\KwOut{\ColumnPairList.}
	
	\Q $\leftarrow$ \EmptyMatrix{$N$, $N$}
	
	\ColumnPairList $\leftarrow$ \EmptyList{}
	
	\For{$k\leftarrow 0$ \KwTo$N - 1$}{
		
		\For{$l\leftarrow k + 1$ \KwTo$N$}{
			
			\Q$[i][j]$ $\leftarrow$ \CalculateQ{$\mathbf{T}$, \QuantizedColumnPairs$[i][j]$}
			
		}
		
	}
	
	\For{$k\leftarrow 0$ \KwTo$\frac{N}{2}$}{
		
		$(i, j)$ $\leftarrow$ \IndexMinimum{\Q}\label{line:index}
		
		\ColumnPairList.\Append{$(i, j)$}
		
		\For{$n\leftarrow 0$ \KwTo$N$}{
				
			\Q.\Clear{$(i, n)$}
			
			\Q.\Clear{$(j, n)$}
			
			\Q.\Clear{$(n, i)$}
			
			\Q.\Clear{$(n, j)$}
				
		}
		
	}
	
	\KwRet{\ColumnPairList}
	
	\caption{Select Column Pairs Pseudocode.}
	\label{alg:pair_selection}
\end{algorithm*}
This algorithm uses a distance metric between quantized and original matrix entries to prioritize the column pairs:
\begin{definition}
	\textit{Quantization distance matrix}  $\mathbf{Q}$ is an $N \times N$ matrix that records all $Q_{k, l}$ combinations, which is defined as follows:
	\begin{equation}
		Q_{k, l} = \sum_{i=1, k \neq l}^{M}|t_{i, k} - \tilde{t}_{i, k}| + |t_{i, l} - \tilde{t}_{i, l}|, \forall(\mathbf{t}_k, \mathbf{t}_l).
	\end{equation}
	Here, $\tilde{t}$ represents the quantized version of an element $t$.	Note that, $Q_{k, l}$ is defined for a column pair $(\mathbf{t}_k, \mathbf{t}_l)$.
	$\mathbf{Q}$ is symmetric because $Q_{i, j}$ equals to $Q_{j, i}$. However, its main diagonal is not defined because it is neither generated nor used.
\end{definition}

\begin{figure*}[htbp]
	\centering
	\begin{subfigure}[b]{0.32\textwidth}
		\centering
		$$
		\mathbf{Q} =
		\begin{bmatrix}
			- & 13 & 47 & 24 & 19 & 43 \\
			13 & - & 56 & 52 & 12 & 23 \\
			47 & 56 & - & 61 & \mathbf{11} & 91 \\
			24 & 52 & 61 & - & 46 & 85 \\
			19 & 12 & \mathbf{11} & 46 & - & 43 \\
			43 & 23 & 91 & 85 & 43 & -
		\end{bmatrix} \rightarrow
		$$
		\caption{Initial $\mathbf{Q}$.}
		\label{fig:F_iteration1}
	\end{subfigure}\hspace{-7.5mm}
	\begin{subfigure}[b]{0.32\textwidth}
		\centering
		$$
		\begin{bmatrix}
			- & \mathbf{13} & - & 24 & - & 43 \\
			\mathbf{13} & - & - & 52 & - & 23 \\
			- & - & - & - & - & - \\
			24 & 52 & - & - & - & 85 \\
			- & - & - & - & - & - \\
			43 & 23 & - & 85 & - & -
		\end{bmatrix} \rightarrow
		$$
		\caption{$\mathbf{Q}$ after the first iteration.}
		\label{fig:F_iteration2}
	\end{subfigure}\hspace{-14mm}
	\begin{subfigure}[b]{0.32\textwidth}
		\centering
		$$
		\begin{bmatrix}
			- & - & - & - & - & - \\
			- & - & - & - & - & - \\
			- & - & - & - & - & - \\
			- & - & - & - & - & \mathbf{85} \\
			- & - & - & - & - & - \\
			- & - & - & \mathbf{85} & - & -
		\end{bmatrix}.
		$$
		\caption{$\mathbf{Q}$ after the second iteration.}
		\label{fig:F_iteration3}
	\end{subfigure}
	\caption{Column pairing with three iterations on an example $\mathbf{Q}$.}
	\label{fig:F_iterations}
\end{figure*}

$\mathbf{Q}$ contains $N^2 - N$ entries, but as the matrix is symmetric, only half of them are sufficient for Algorithm \ref{alg:pair_selection}. Using it, $\frac{N}{2}$ column pairs are selected by prioritizing those with the lowest $Q_{k, l}$. This selection is exemplified in Figure \ref{fig:F_iterations}, which shows a $\mathbf{Q}$ matrix for $N = 6$. In part (a), 11 is the minimum value of $\mathbf{Q}$. Its indices are selected to form the first column pair, $(\mathbf{t}_3, \mathbf{t}_5)$. The rows and columns using these indices are cleaned to finish the first iteration as shown in Figure \ref{fig:F_iterations}(\subref{fig:F_iteration2}). The minimum value among the remaining values is 13. Its indices point the next column pair, $(\mathbf{t}_1, \mathbf{t}_2)$. After cleaning, the used columns and rows are cleaned as shown in Figure \ref{fig:F_iterations}(\subref{fig:F_iteration3}); the remaining columns are paired: $(\mathbf{t}_4, \mathbf{t}_6)$. Since the matrix is empty, the process finished. This algorithm ensures that all columns are paired, and each column is used exactly once. The final column pair list consists of $(\mathbf{t}_3, \mathbf{t}_5)$, $(\mathbf{t}_1, \mathbf{t}_2)$, and $(\mathbf{t}_4, \mathbf{t}_6)$.

The procedure concludes as the resulting quantized matrix is filled with the selected quantized column pairs in the replacement step (line \ref{line:update} in Algorithm \ref{alg:matrix_quantization}).

\subsection{The Size of the Compressed Matrix After the Quantization}
\label{cha:method5}

\begin{figure}
	\centering
	\includegraphics[width=0.475\textwidth]{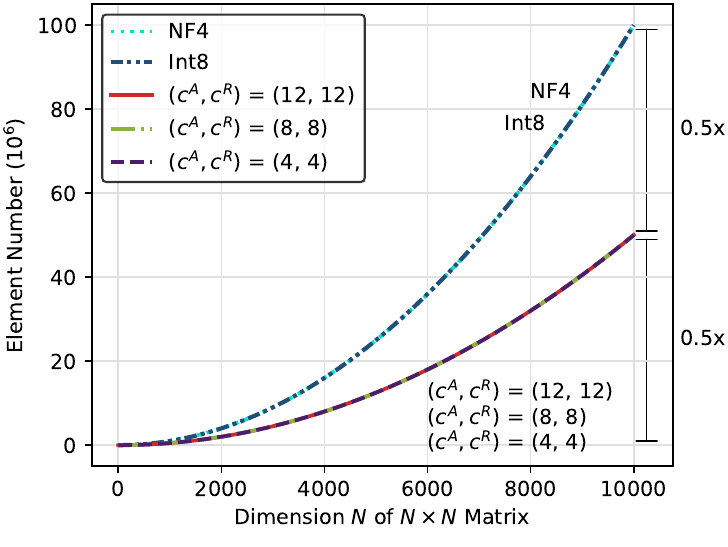}
	\caption{Element-wise compressed size comparison for a group of configurations on square matrices.}
	\label{fig:storage_size_element}
\end{figure}

Let $\tilde{\mathbf{T}}$ represent the AxRy-quantized version of matrix $\mathbf{T}$. Recall that each column pair is represented with a lookup table containing $c^A + c^R$ elements (Figure\hyperref[fig:method2]{~\ref*{fig:method2}(d)}). As there are $M$ rows in the matrix, those elements are referenced $M$ times for each pair (Figure\hyperref[fig:method3]{~\ref*{fig:method3}(a)}). Then, the number of elements to represent each column pair, $S^{pair}$, is given as,
\begin{equation}
	\label{equ:element_number_column}
	S^{pair} = M + c^A + c^R.
\end{equation}
A matrix contains $\frac{N}{2}$ column pairs. Since the columns do not preserve the original order, $N$ elements are required to record the order. So, the size of $\tilde{\mathbf{T}}$ in terms of elements becomes
\begin{equation}
	\label{equ:element_number}
	S^{quantized} = [\frac{N}{2} (M + c^A + c^R)] + N.
\end{equation}
See that the size of the original matrix $\mathbf{T}$ is $MN$. Then, the percentage of the size of the AxRy-quantized matrix compared to the original matrix, $\frac{S^{quantized}}{S^{original}}$, is labeled as $\alpha^{element}$, and given as
\begin{equation}
	\label{equ:element-wise_compression}
	\begin{split}
		\alpha^{element}
		= & \frac{[\frac{N}{2} (M + c^A + c^R)] + N}{M N} \times 100\%\\
		= & \frac{M + c^A + c^R + 2}{2M} \times 100\%.
	\end{split}
\end{equation}
Equation (\ref{equ:element-wise_compression}) shows that the element-wise compressed size ratio does not depend on $N$, but is defined by $M$, $c^A$, and $c^R$. Thus, the compression is effective when $M \gg c^A + c^R$. For very high numbers of $M$, the element-wise compressed size converges to $50\%$ of the original one, as each column pair contains two columns. As shown in Figure \ref{fig:storage_size_element}, Int8 and NF4 datatypes have the same number of elements because they do not use a lookup table to represent multiple element groups with a single element. The proposed method has slightly more than half as many elements as Int8 and NF4 due to Equation (\ref{equ:element-wise_compression}).


Similar computations are also carried out over bit widths, $\omega$. 
The proposed method does not impose restrictions on the angle and radius datatypes. They can be selected from any conventional or custom datatypes. Then, their bitwidths, $\omega_{C^A}$ and $\omega_{C^R}$, are decided by the user. The lookup table size is determined by $c^A$ and $c^R$. Let $v$ denote a pointer indicating an element $(\tilde{a}, \tilde{r})$ in the lookup table. Hence, the size of the indicators, $\omega_v$, is given as
\begin{equation}
	\label{equ:l_bit}
	\omega_v = \lceil \log_2 (c^A \times c^R) \rceil.
\end{equation}
Using $\omega_v$, $\omega_{C^A}$, and $\omega_{C^R}$, the number of bits to show a column pair, $s^{pair}$, is calculated as
\begin{equation}
	\label{equ:bit_number_column}
	s^{pair} = M \omega_v + c^A \omega_{C^A} + c^R \omega_{C^R}.
\end{equation}
Recall that the order of $N$ columns is recorded with $N$ numbers. The bit width of the column indices, $\omega_N$, is calculated as
\begin{equation}
	\label{equ:n_bit}
	\omega_N = \lceil \log_2 N \rceil.
\end{equation}
Thus, the equation for the bit size of the compressed matrix becomes
\begin{equation}
	\label{equ:bit_number}
	s^{quantized} = [\frac{N}{2} (M \omega_v + c^A \omega_{C^A} + c^R \omega_{C^R})] + N \omega_N.
\end{equation}

\begin{figure}
	\centering
	\includegraphics[width=0.475\textwidth]{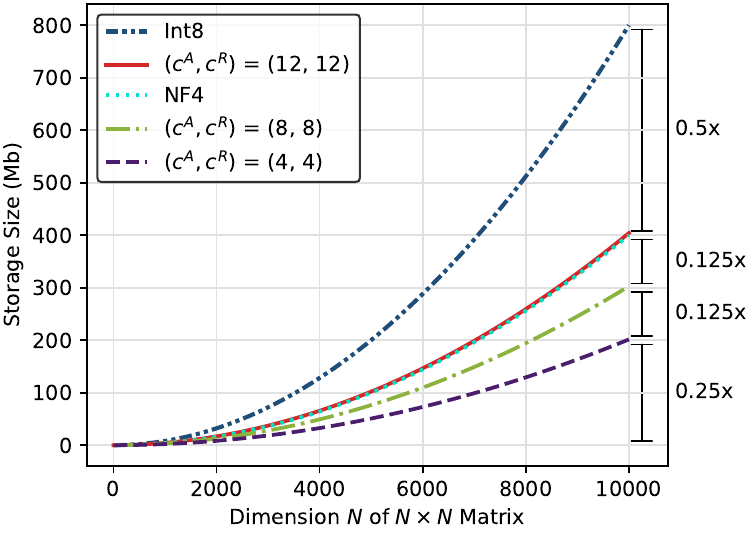}
	\caption{Bit-wise compressed size comparison for a group of configurations on square matrices, where $\omega_{C^A} = \omega_{C^R} = 32$.}
	\label{fig:storage_size}
\end{figure}

Let $\omega_t$ be the size of an element of matrix $\mathbf{T}$. Then, the bit size of the original matrix is $M N \omega_t$. Thus, the percentage of the total bits of the AxRy-quantized matrix compared to the original matrix, $\frac{s^{quantized}}{s^{original}}$, is labeled as $\alpha^{bit}$, and given as
\begin{equation}
	\label{equ:bit-wise_compression}
	\begin{split}
		\alpha^{bit} = & \frac{[\frac{N}{2} (M \omega_v + c^A \omega_{C^A} + c^R \omega_{C^R})] + N \omega_N}{M N \omega_t} \times 100\%\\
		= & \frac{(M \omega_v + c^A \omega_{C^A} + c^R \omega_{C^R}) + 2 \omega_N}{2 M \omega_t} \times 100\%.
	\end{split}
\end{equation}
Effectively, $c^A$ and $c^R$ are selected as small numbers compared to $M$. So, $\omega_v$ appears as a small number, too. Let assume that $\omega_t$, $\omega_{C^A}$, and $\omega_{C^R}$ are at most $\omega_t$. When $M$ and $N$ gets very large, the ratio approaches to $\frac{\omega_v}{2\omega_t} + \frac{\log{N}}{M\omega_t}$. To visualize its effect, three AxRy configurations are plotted in Figure \ref{fig:storage_size} along with Int8 and NF4 datatypes to compare bit-wise compressed sizes on square matrices, where $N \in [1, 10000]$ and $\omega_{C^A} = \omega_{C^R} = 32$. The first AxRy configuration example, $(c^A, c^R) = (12, 12)$, shows similar performance with NF4 since $\omega_v = 8$ and also NF4 requires 8 bits to show an element pair. They yield a storage size of nearly half of the Int8 configuration. The remaining AxRy examples, $(c^A, c^R) = (8, 8)$ and $(c^A, c^R) = (4, 4)$, produce smaller sizes than NF4 as their $\omega_v$ are equal to 6 and 4 respectively. The storage sizes of the related matrices are 37.5\% and 25\% of the Int8 implementations, respectively. This gap is due to the fact that Int8 represents every element pair with 16 bits.

\subsection{Design Space Exploration}
\label{subsec:desing_space_exploration}

\begin{figure}
	\centering
	\includegraphics[width=0.475\textwidth]{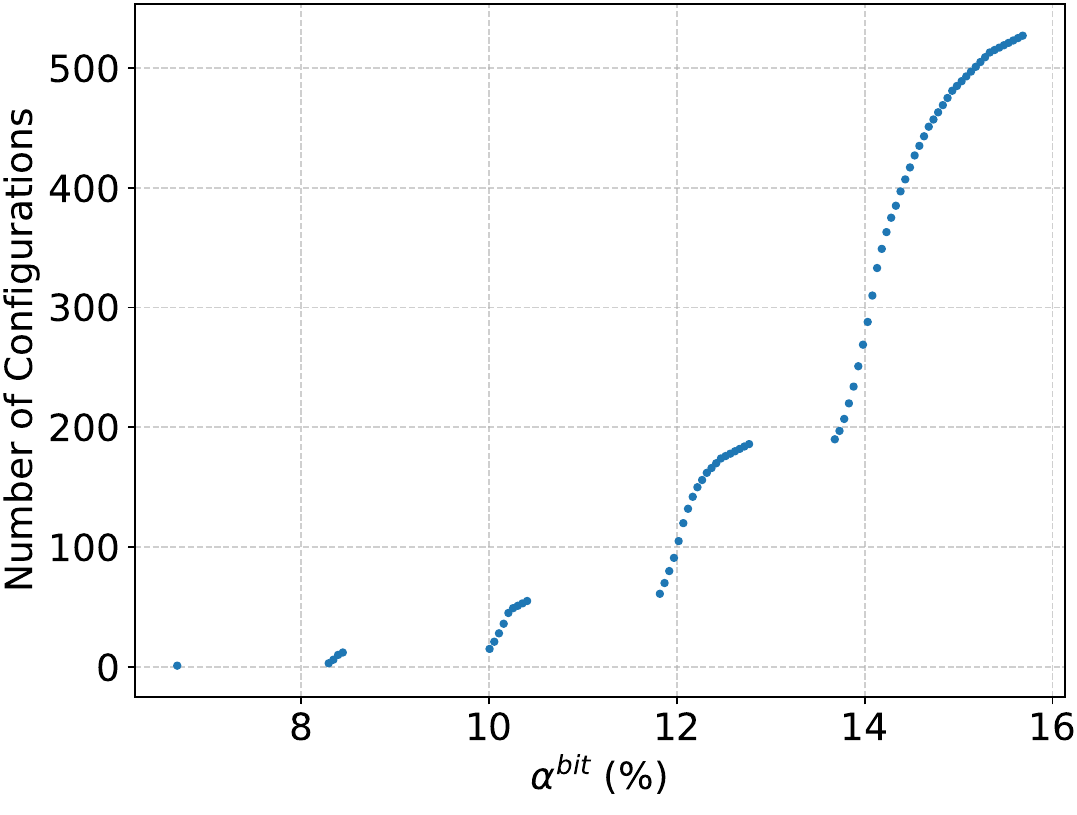}
	\caption{The number of configurations achieving up to the given $\alpha^{bit}$ for a $1000 \times 1000$ matrix, where $\omega_t = 32$.}
	\label{fig:cumulative_sizes}
\end{figure}

In a realistic usecase, the designers may provide the maximum amount of storage size as a threshold, and request the optimum $c^A$ and $c^R$ values instead of running all configurations one by one in Figure  \ref{fig:cumulative_sizes}, which shows the number of possible configurations to explore for a given $\alpha^{bit}$. This figure reveals that even though the ratio increases linearly, the number of possible configurations increases exponentially. 

To limit the search space, upper and lower thresholds can be imposed in line with the requirements of the target system. The smallest size matrix after compression with AxRy is achieved at $(c^A, c^R) = (4, 4)$. Here, $\alpha^{bit} = 6.3\%$. So, this configuration constitutes the lowest bound. For $\alpha^{bit} = 14$, there are 269 configurations. For $\alpha^{bit} = 12$, there are 91 configurations. If the search range is restricted to $\alpha^{bit} = [12, 14]$, then it is sufficient to search only $269 - 91 = 178$ different configurations.

Further reduction in the overall search time can be achieved by running the Clustering Phase only once and reusing it all other configurations in the search space.
\begin{definition}
	Let $\phi$ denote the set of $c^A$ configurations. Similarly, let $\rho$ denote the set of $c^R$ configurations.
\end{definition}
The number of possible configurations to be searched are $|\phi| \times |\rho|$. However, the Clustering Phase for multiple configurations can be completed in $|\phi| + |\rho|$ steps instead of $|\phi| \times |\rho|$ steps, as clustering in each dimension is done separately at each dimension as shown in Figure\hyperref[fig:method2]{~\ref*{fig:method2}(c)}. Say, $|\phi| = 3$, $|\rho| = 2$. Then, there will be three clustering phases for $\forall c^A \in \phi$ and two clustering phases for $\forall c^R \in \rho$. Note that there are $|\phi| \times |\rho|$ lookup tables which can be formed by matching every $c^A \in \phi$ with every $c^R \in \rho$. Then, the remaining steps of Algorithm \ref{alg:matrix_quantization} can be carried out for each configuration separately. The configuration with the best success metric is selected to quantize the matrix $\mathbf{T}$.

\section{Experiments and Results}
\label{sec:experiments}

The constructed models and used datasets are explained in Section \ref{subsec:experiment_setup}. The effects of $c^A$ and $c^R$ selection over the quantization distance and accuracy are analyzed. The size and accuracy are compared with the Int8 and NF4 datatypes. The runtime of the proposed method is analyzed in Section \ref{subsec:runtime}.

\subsection{Experiment Setup}
\label{subsec:experiment_setup}

A set of experiments is conducted using four different Deep Learning tasks to analyze the effects of quantization on both the matrix itself and matrix multiplication. The purpose of the multiple model bases and data selections is to demonstrate the effects of quantization across different domains and model types.

The ConvNeXtV2-Atto model is the smallest one in the second generation of the ConvNeXt, autoencoder-based image classifier series \cite{woo2023convnext}. A pretrained sample is acquired from the Timm library \cite{rw2019timm}. It consists of $3.4 \times 10^6$ parameters and 25 matrix-multiplication layers, as it is an autoencoder-based model. It is trained with the CIFAR10 dataset \cite{krizhevsky2009learning}. It contains 10 classes, with 50000 training and 10000 test images distributed equally. 24 of 25 matrices are quantized because the last layer has 10 rows corresponding to the 10 classes of the CIFAR10 dataset. The quantized layers form 88.3\% of the model.

A simple Multi-Layer Perceptron (MLP) model is trained with the Human Activity Recognition Trondheim (HARTH) dataset \cite{logacjovHARTHHumanActivity2021}. It is time-series data from the Internet of Things (IoT) domain. Two three-axial accelerometers are attached to the thighs and lower backs of 22 subjects. Their activities are recorded at 50 samples per second over two hours. The axis values of both accelerometers are grouped to prepare the data for the model. A five-second window is slid with one-second steps. A window contains 1500 values as five-second window $\times$ 50 samples $\times$ two accelerometers $\times$ three axes $=$ 1500. 37727 inputs are created in this way. Activities are labeled with twelve actions. Similar actions are merged because the dataset is imbalanced and contains fewer samples from those classes. The resulting eight classes are used to build a three-layered MLP model. It consists of $2 \times 10^5$ elements. The last layer is not quantized because it contains only eight rows, equal to the number of classes. The quantized layers form 99.6\% of the model.

A simplified version of the PatchTST transformer model, comprising two transformer encoder blocks, is constructed for time-series prediction in the third experiment \cite{Yuqietal-2023-PatchTST}. The model consists of $3 \times 10^5$ elements, including a convolutional patch embedding layer, two stacked Transformer encoder blocks, and a final linear projection layer. Four matrices from each encoder block and the final layer, a total of 9 matrices, are quantized. Those layers form 94.3\% of the model. The ETTm2 dataset from the ETT-small set is used to build the prediction model \cite{DBLP:journals/corr/abs-2012-07436}. Load and oil temperatures are measured at an electrical transformer, with seven attributes sampled every 15 minutes. A sliding window with a 128-sample length and a 4-sample stride is applied to collect input and output samples. The first 96 samples are used for the look-back, and the next 32 are used for prediction. Since some sensors are temporarily broken, some attributes are not recorded for some hours. Up to 48 consecutive missing samples are interpolated between the start and end values in an attribute. Longer missing sequences are ignored from the sample collection. 11414 samples are collected and split in a 4:1 ratio for training and testing. The values are normalized to the 0-1 range, and Mean Squared Error (MSE) is used to measure accuracy.

The same architecture as the ETT Prediction model is used in the fourth experiment on the OpenPhoto image reconstruction dataset \cite{sut_crack_2023}. The layers are enlarged to improve the accuracy, so the number of parameters is increased to $10^6$. The input images are tiled and fed to the model. So, the convolutional patch embedding layer is replaced with a linear projection layer that maps each flattened patch vector into the hidden dimension. It is followed by two encoder blocks and a final projection layer. Including the first layer, a total of 10 matrices are quantized. Those layers form 99.5\% of the model. The OpenPhoto dataset consists of 4500 training and 500 test images. Each image has its original and damaged versions. The accuracy is measured using the Peak Signal-to-Noise Ratio (PSNR) between the reconstructed image and its original.

\subsection{Analysis of Quantization Distance and Accuracy}
\label{subsec:accuracy_and_qd}

The success of quantization is measured in two ways: the distance between the original and quantized matrices and the deviation in the results. The experiments are performed on $(\phi, \rho) \in ([4, 12], [4, 12])$ range. The smallest $c^A$ is selected as $4$ because every element pair can appear in exactly one of the four different Cartesian quadrants. Though the smallest $c^R$ can be 1, the minimum $c^R$ in the experiments is selected as 4 to match with $c^A$.

\begin{figure*}
	\centering
	\includegraphics[width=1.0\textwidth]{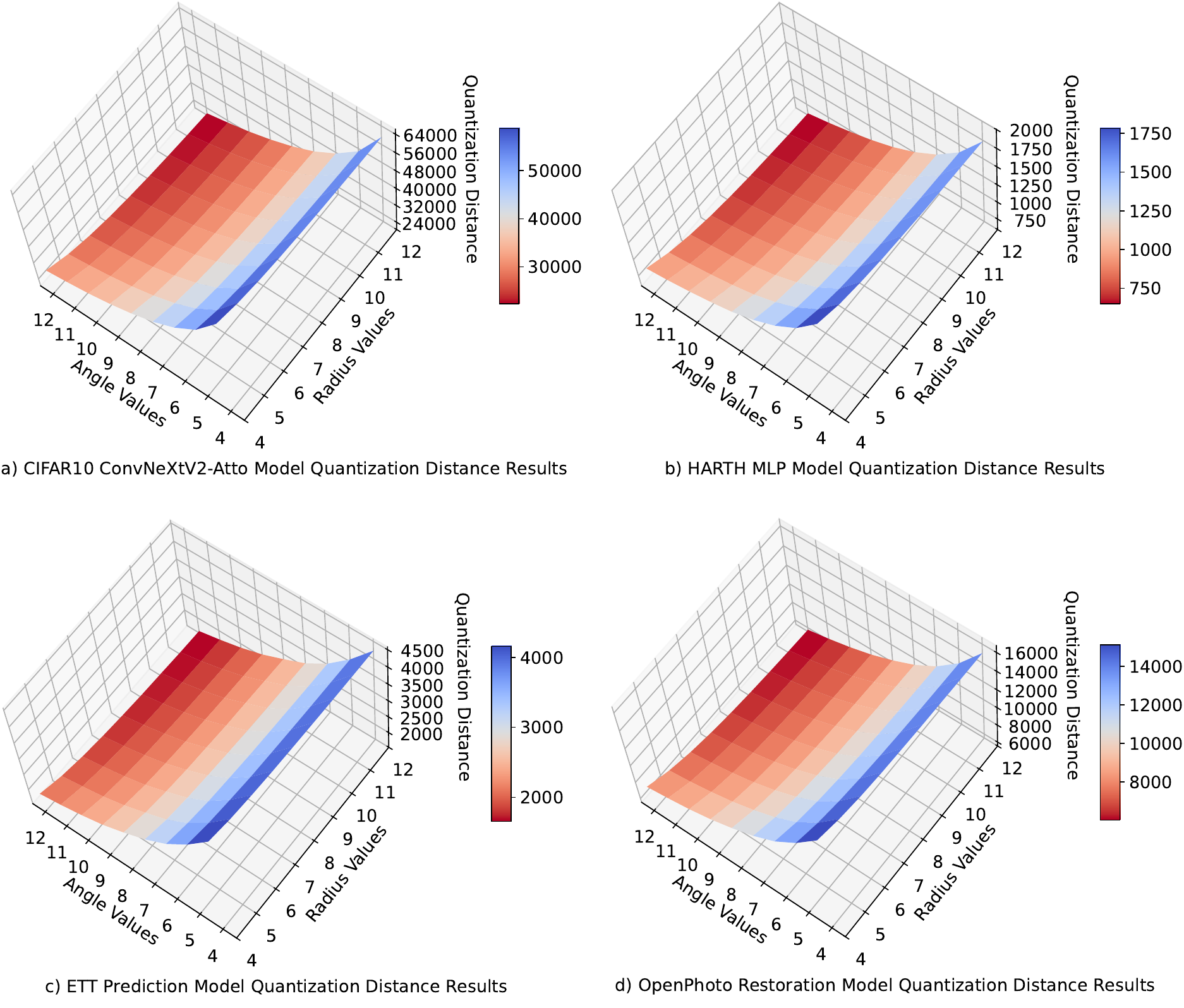}
	\caption{The model quantization distance results for $(\phi, \rho) \in ([4, 12], [4, 12])$.}
	\label{fig:all_qd}
\end{figure*}

The quantization distance of a matrix, $D_\mathbf{T}$ is calculated as follows:
\begin{equation}
	D_\mathbf{T} = \sum_{i=1}^{M}\sum_{j=1}^{N} |t_{i, j} - \tilde{t}_{i, j}|
\end{equation}
The quantization distance of a model is the sum of $D_\mathbf{T}$ values of all quantized layers. $\omega_{C^A}$ and $\omega_{C^R}$ are set to 32 bits in the AxRy form. The quantization distance results are shown in Figure \ref{fig:all_qd}.
The results ensure that, for any configuration pair, the quantization distance decreases when either $c^A$ or $c^R$ is incremented by one. The tendency of the quantization distance shows that the angle parameter is more significant than the radius parameter. The worst results occur in the row where $c^A = 4$. Increasing $c^A$ dramatically reduces the quantization distance, while increasing $c^R$ slightly reduces it.

\begin{figure}
	\centering
	\includegraphics[width=0.475\textwidth]{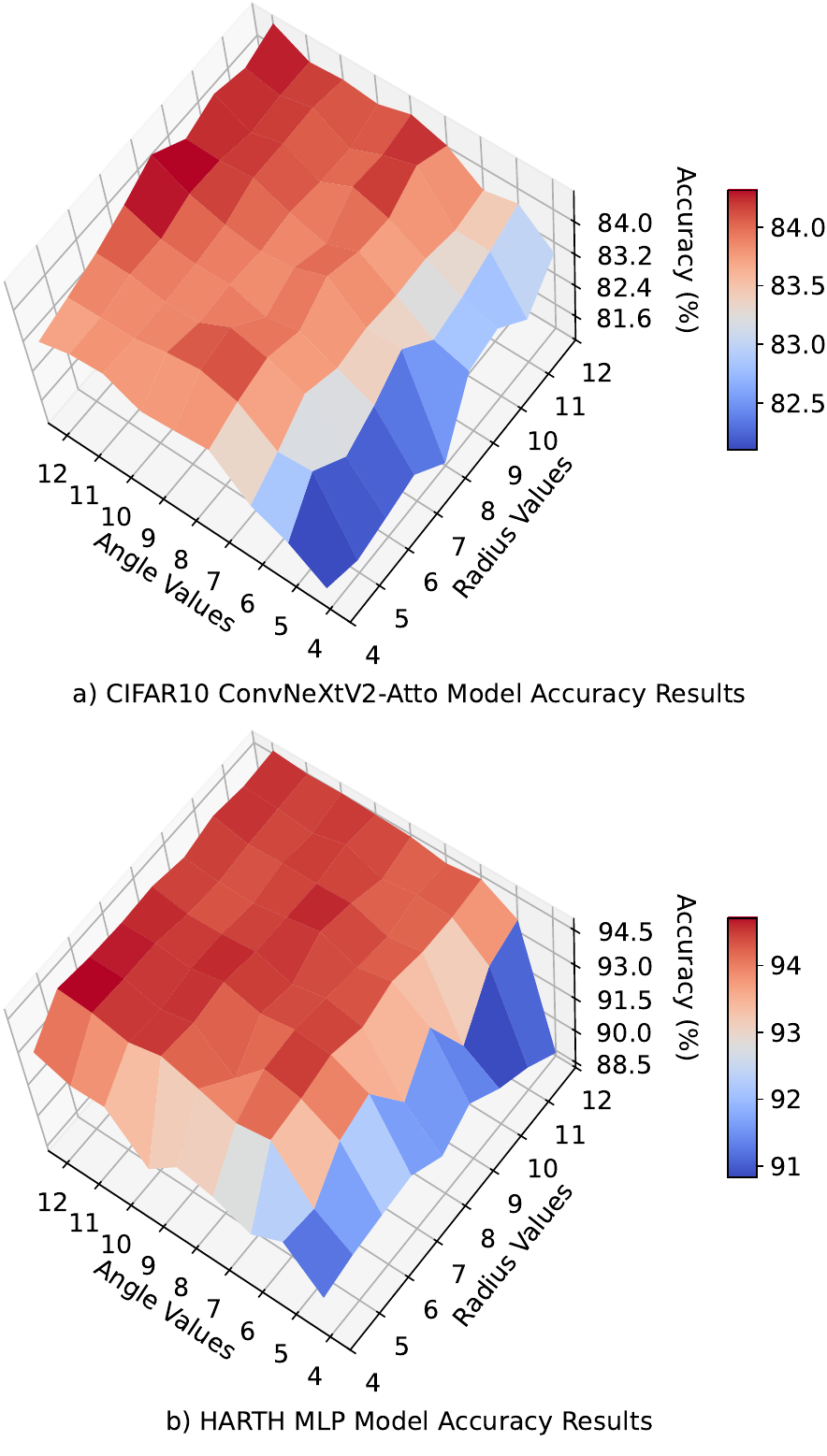}
	\caption{The accuracy results for $(\phi, \rho) \in ([4, 12], [4, 12])$.}
	\label{fig:results_accuracy}
\end{figure}

\begin{figure}
	\centering
	\includegraphics[width=0.475\textwidth]{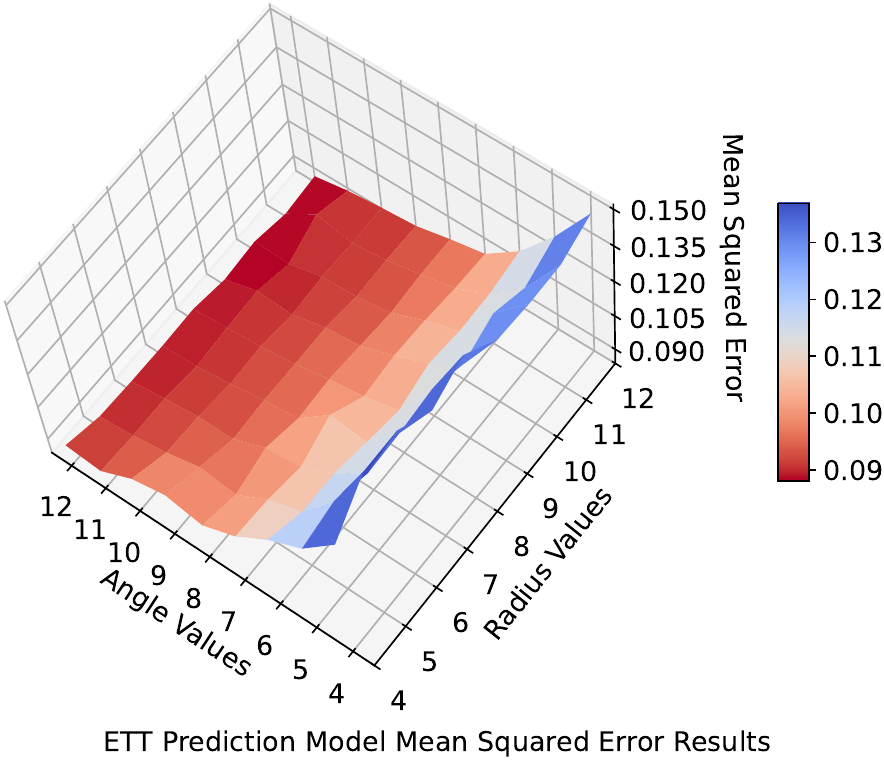}
	\caption{The MSE results for $(\phi, \rho) \in ([4, 12], [4, 12])$.}
	\label{fig:results_mse}
\end{figure}

\begin{figure}
	\centering
	\includegraphics[width=0.475\textwidth]{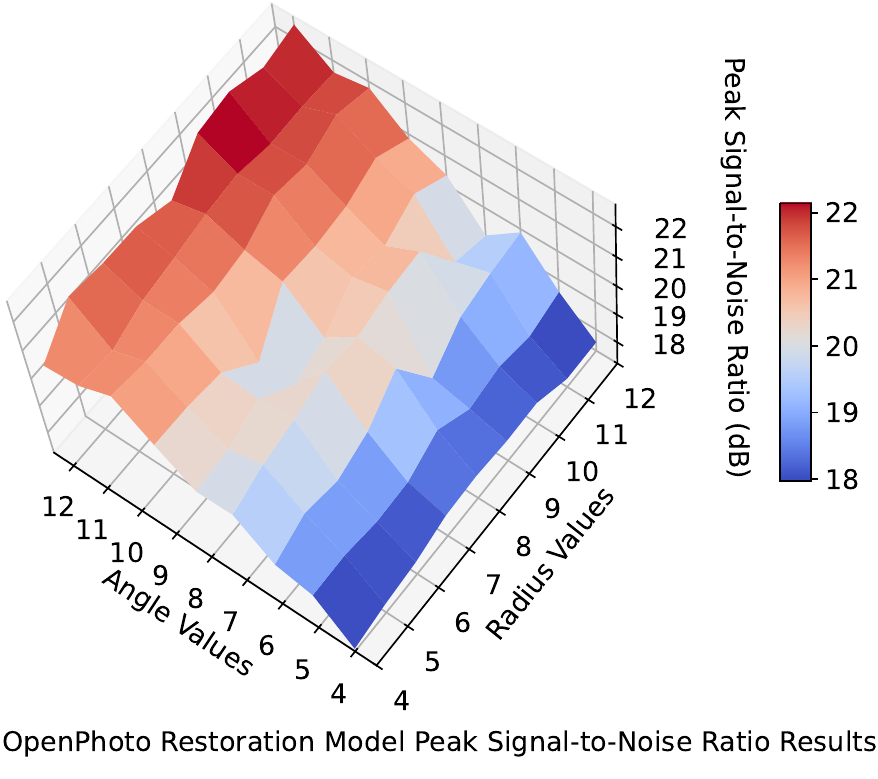}
	\caption{The PSNR results for $(\phi, \rho) \in ([4, 12], [4, 12])$.}
	\label{fig:results_psnr}
\end{figure}

The accuracy results for the CIFAR10 ConvNeXtV2-Atto model and HARTH MLP model are shown in Figure \ref{fig:results_accuracy}.
They show a similar tendency to the quantization distance results. Increasing $c^A$ yields better results than increasing $c^R$. However, the values do not form a smooth curve. Incrementing $c^A$ or $c^R$ slightly reduces accuracy at some points. The MSE results for the ETT Prediction model are shown in Figure \ref{fig:results_mse}.
MSE values are expected to be lower for better results. The results show a similar slope with quantization distance values of the model. They improve significantly by increasing $A$, and minor fluctuations occur through changing $R$. The PSNR results for the OpenPhoto Restoration model are shown in Figure \ref{fig:results_psnr}.
The results form increasing and fluctuating values from $(c^A, c^R) = (4, 4)$ to $(c^A, c^R) = (12, 12)$. In this model, increasing $c^R$ improves the results around $c^R = 8$.

Incrementing $c^A$ or $c^R$ by one ensures that the quantization distance decreases. However, the success metric (accuracy, MSE, or PSNR) does not improve at some increments. The reason for this discrepancy is that two consecutive configurations may construct different quantization points. Some neurons are more effective than others, and quantization does not change the parameter values equally. For this reason, the success metric results do not form a smooth curve as occurs in the quantization distance results.

The angle and radius parameters contribute equally to the compression size. However, both the quantization distance and success metric results indicate that the angle parameter dominates the radius parameter in determining quantization success. This is due to the fact that shifting the radius of a point only changes the magnitudes of its $x$ and $y$ components of an element pair, whereas changing the angle may change their signs after clustering. Hence, better results are obtained when $c^A > c^R$.

\subsection{Compressed Size and Accuracy Evaluation}
\label{subsec:size_and_accuracy}

\begin{table*}
	\centering
	\caption{The Success Metrics Results.}
	\begin{tabular}{|r||r|r|r|r|r|}
		\hline \shortstack{\rule{0pt}{2.6ex}Test\\(Metric)\rule[-1.2ex]{0pt}{1.2ex}} & Baseline & Int8 & NF4 & \shortstack{Performance\\Optimized AxRy} & \shortstack{AxRy\\$(c^A, c^R)=(4, 4)$} \\ \hline
		\shortstack{\rule{0pt}{2.6ex}CIFAR10\\(Accuracy)\rule[-1.2ex]{0pt}{1.2ex}} & \shortstack{84.51\%\\\text{ }} & \shortstack{84.61\%\\\text{ }} & \shortstack{84.49\%\\\text{ }} & \shortstack{84.65\%\\$(c^A, c^R)=(12, 8)$} & \shortstack{81.59\%\\\text{ }} \\ \hline
		\shortstack{\rule{0pt}{2.6ex}HARTH\\(Accuracy)\rule[-1.2ex]{0pt}{1.2ex}} & \shortstack{94.75\%\\\text{ }} & \shortstack{94.70\%\\\text{ }} & \shortstack{94.58\%\\\text{ }} & \shortstack{94.83\%\\$(c^A, c^R)=(12, 5)$} & \shortstack{90.33\%\\\text{ }}\\ \hline
		\shortstack{\rule{0pt}{2.6ex}ETT\\(MSE)\rule[-1.2ex]{0pt}{1.2ex}} & \shortstack{0.079\\\text{ }} & \shortstack{0.246\\\text{ }} & \shortstack{0.251\\\text{ }} & \shortstack{0.085\\$(c^A, c^R)=(12, 11)$} & \shortstack{0.136\\\text{ }}\\ \hline
		\shortstack{\rule{0pt}{2.6ex}OpenPhoto\\(PSNR)\rule[-1.2ex]{0pt}{1.2ex}} & \shortstack{24.47\\\text{ }} & \shortstack{4.89\\\text{ }} & \shortstack{5.38\\\text{ }} & \shortstack{22.6\\$(c^A, c^R)=(12, 10)$} & \shortstack{17.33\\\text{ }}\\ \hline
	\end{tabular}
	\label{tab:performance_metrics}
\end{table*}

The proposed method is compared with the Int8 and NF4 datatypes from the bitsandbytes quantization library \cite{dettmers2022llmint8} on the models in Section \ref{subsec:experiment_setup}. The matrix multiplication layers of the models are quantized with Int8, NF4, and five AxRy configurations with different $\omega_v$ values. The smallest AxRy configuration is selected as $(c^A, c^R) = (4, 4)$ whereas the largest AxRy configuration is found automatically by the design exploration method explained in Section \ref{subsec:desing_space_exploration} so that the selected configuration remains in the 8\% range of the baseline configuration. The achieved success scores for all configurations are given in Table \ref{tab:performance_metrics}.
This table also shows that in some cases, quantization removes a portion of the noise. In AxRy configurations, accuracy surpasses the baseline, yielding better results. In the CIFAR10 Atto model, $(c^A, c^R) = (12, 8)$ configuration reaches 84.65\% accuracy, and Int8 reaches 84.61\% while the baseline is 84.51\%. In the HARTH MLP model, $(c^A, c^R) = (12, 5)$ configuration reaches 94.83\% while the baseline is 94.75\%. In other experiments, the best $(c^A, c^R)$ configurations show performance close to the baseline models.

Recall that $\omega_v = 4$ for $(c^A, c^R) = (4, 4)$. At this configuration, success metric decreases by more than 2\% in classification models and more than 20\% in prediction and restoration models as shown in Table \ref{tab:performance_metrics}. This is due to the fact that the CIFAR10 Atto and HARTH MLP models produce a single classification score for each input image while the ETT Prediction and OpenPhoto Restoration models construct a group of values as the outputs. Construction models require greater precision, while classification models require less.
Table \ref{tab:performance_metrics} shows that the Int8 and NF4 datatypes show similar performance to the AxRy method in the classification models, but their performance weakens in the construction models.

\begin{figure*}
	\centering
	\includegraphics[width=1.0\textwidth]{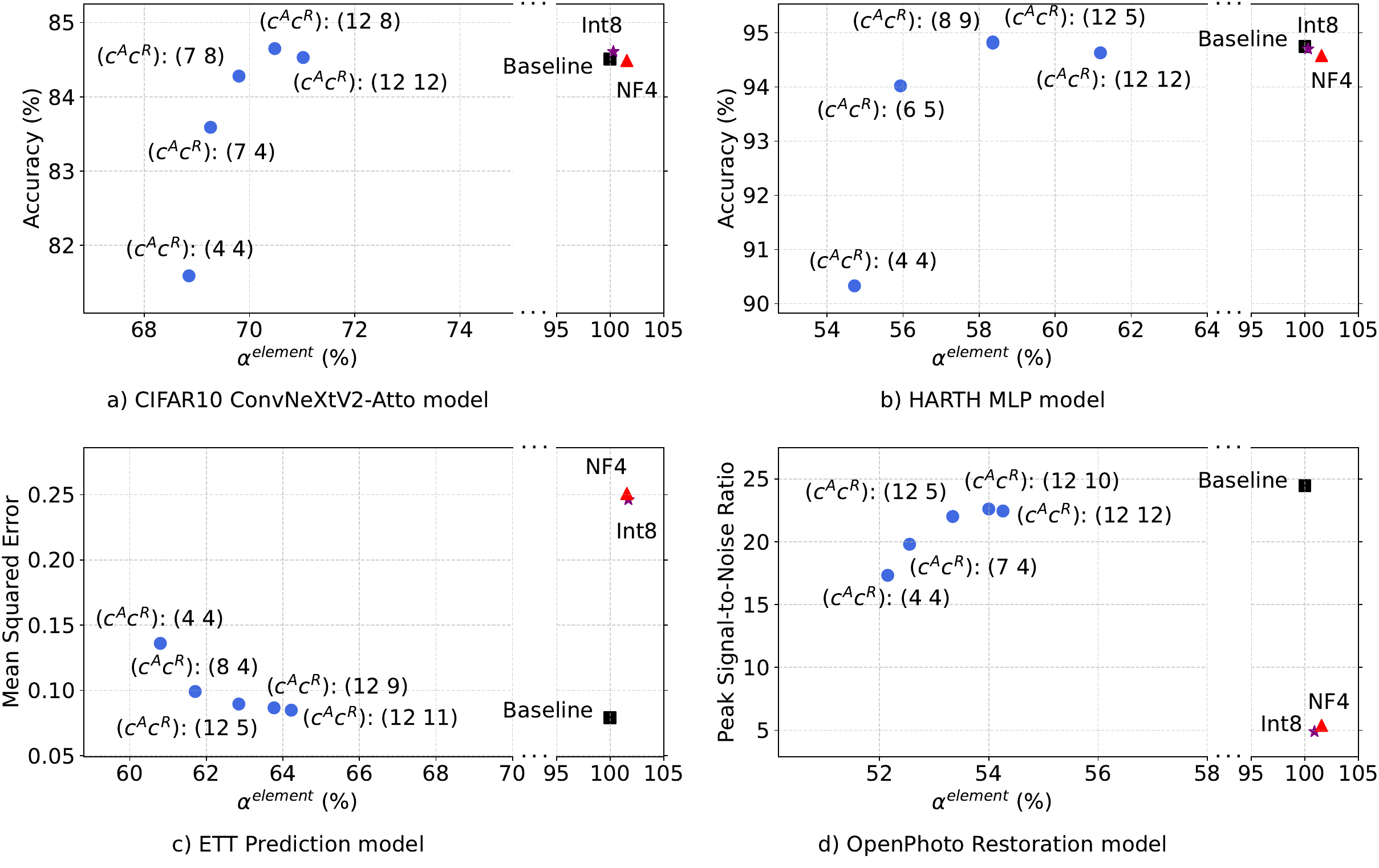}
	\caption{The element-wise compression results for the models.}
	\label{fig:results_compression_elementwise}
\end{figure*}

\begin{figure*}
	\centering
	\includegraphics[width=1.0\textwidth]{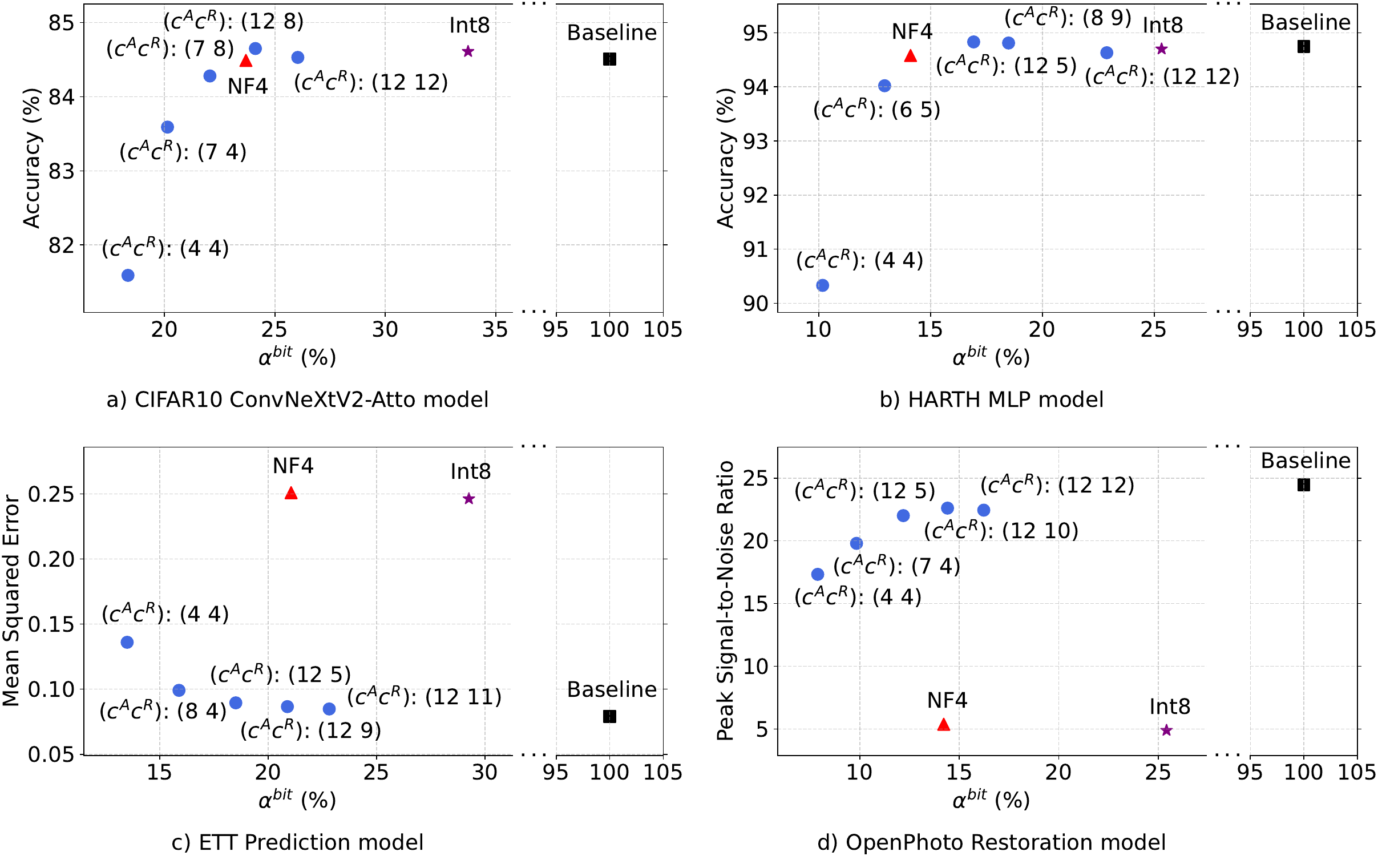}
	\caption{The bit-wise compression results for the models.}
	\label{fig:results_compression}
\end{figure*}

While measuring the compressed model sizes, it has to be recalled that the Int8 and NF4 datatypes include scaling factors and offsets \cite{dettmers2022llmint8}. Another important thing to mention is that the layers without matrix multiplications are not quantized. Figures \ref{fig:results_compression_elementwise} and \ref{fig:results_compression} present the sizes of the models with respect to $\alpha^{element}$ and $\alpha^{bit}$. In all figures, $\alpha^{element}_{\text{baseline}}$ and $\alpha^{bit}_{\text{baseline}}$ are given as 100\% since it is not compressed.

The element sizes of Int8 and NF4 are calculated by counting the elements in their quantized forms. The sizes of the AxRy forms are calculated using Equation (\ref{equ:element_number}). The results are shown in Figure \ref{fig:results_compression_elementwise}.
The compressed sizes of Int8 and NF4 slightly exceed the original form in terms of element count due to the scaling factors and offsets. They also do not compress element-wise because each element is referenced by a single indicator. However, AxRy configurations exhibit more than 30\% compression compared to the baseline. 

The model sizes in terms of bits are calculated using the checkpoint files excluding the metadata. Int8 is 8 bits, and NF4 is 4 bits. As those methods add scaling factors to the quantized layers, their respective compressed models are not exactly one-fourth or one-eighth of the original models, which are obtained after training with single precision floating point numbers. The results are shown in Figure \ref{fig:results_compression}.
In all experiments, the NF4 datatype shows similar performance to the Int8 datatype while compressing 8\% to 10\% more than the baseline. The Int8 and NF4 datatypes reduce data resolution because their bit sizes are limited to 8 and 4 bits, respectively. On the other hand, the target datatype is set to 32-bit floating point in AxRy for the experiments. 
In classification models, NF4 takes place between AxRy configurations. NF4 achieves lower accuracy than slightly larger-sized AxRy configurations though the compression amounts are similar. In the prediction and restoration models, NF4 yields an MSE that is $3\times$ higher and a PSNR that is $4\times$ lower than AxRy at a similar size. AxRy achieves compressed size ratios of 12\% for the restoration model and 18\% for the prediction model, while sacrificing 13\% MSE and 10\% PSNR. Int8 provides performance similar to NF4 but at the cost of more than 1.5x the model size in all cases.

\subsection{Design Space Exploration for Execution Time}
\label{subsec:runtime}

In this section, the runtime of the design space exploration method explained in Section \ref{subsec:desing_space_exploration} is evaluated. For this purpose, an AMD Ryzen 7 350 Laptop CPU equipped with dual-channel 24 GB 8000 MT/s RAM is used. The program is divided into ten processes to speed up execution of the Clustering Phase.

The first runtime experiment is performed on each model to measure the time duration of the Clustering Phase and the remaining phases on a single configuration. The average time ratios of the phases in the overall runtime for a single configuration are listed in Table \ref{tab:runtime}. The results show that the cluster center calculation takes the most time. Therefore, reusing the set of center can save significant time during configuration search on a given $\phi \times \rho$ relation.

The second runtime experiment is realized over $(\phi, \rho) = ([4 - 12], [4 - 12])$. Here, there are $9 \times 9 = 81$ different configurations. 
Recall that 1D-clustering explained in Section \ref{subsec:desing_space_exploration} reduces this phase to $9 + 9 = 18$ iterations while the remaining phases are executed for 81 times. Hence, the results for the given $\phi \times \rho$ relation on the specified benchmark tests are listed in Table \ref{tab:runtime_all}. It can be seen that the design space exploration runtime can be reduced to 30\%-53\% of the unoptimized version.

\begin{table}
	\centering
	\caption{The Average Runtime Percentage of the Phases for a Single Configuration.}
	\begin{tabular}{|r||r|r|r|r|}
		\hline
		\rule{0pt}{2.4ex}Models & CIFAR10 & HARTH & ETT & OpenP. \\ \hline
		\hline
		\rule{0pt}{2.4ex}Runtime & 1 h & 10 min & 50 s & 7 min \\ \hline
		\hline
		\shortstack{\rule{0pt}{2.4ex}Clustering\\ Phase} & \textbf{90\%} & \textbf{82\%} & \textbf{60\%} & \textbf{87\%} \\ \hline
		\shortstack{\rule{0pt}{2.4ex}Remaining\\ Phases} & 10\% & 18\% & 40\% & 13\% \\ \hline
	\end{tabular}
	\label{tab:runtime}
\end{table}

\begin{table}
	\centering
	\caption{The Average Runtime of the Design Space Exploration Method for $(\phi, \rho) = ([4 - 12], [4 - 12])$.}
	\begin{tabular}{|r||r|r|r|r|}
		\hline
		\rule{0pt}{2.4ex}Models & CIFAR10 & HARTH & ETT & OpenP. \\ \hline
		\hline
		\shortstack{\rule{0pt}{2.4ex}Without\\Reuse} & 81 h & 8 h & 67 min & 9.5 h \\ \hline
		\shortstack{\rule{0pt}{2.4ex}With\\Reuse} & 24 h & 5 h & 36 min & 3 h \\ \hline
		\shortstack{\rule{0pt}{2.4ex}Optimized\\ \rule{1cm}{0.4pt}\\Unoptimized} & 30\% & 37\% & 53\% & 32\% \\ \hline
	\end{tabular}
	\label{tab:runtime_all}
\end{table}


\section{Conclusion}
\label{sec:conclusion}

In this study, a quantization method, AxRy, is proposed to utilize the CSE concept in CMM. The compression ratio is adjusted using the $c^A$ and $c^R$ parameters. It provides an adjustable compression compared to single-result Int8 and NF4 datatypes. It broadens hardware deployment options, since any available datatype on the hardware market can be used for the quantized form of the matrix. It outperforms the results of the time prediction and image restoration models by achieving $3\times$ lower MSE and $4\times$ higher PSNR. The proposed method and NF4 achieve similar accuracy, but in all models, the proposed method provides higher compression rates than NF4. It yields 77\%--87\% compression within less than 1\% accuracy loss compared to the baseline, but the compression ratios can be increased at the cost of more success metric reduction.

\bibliographystyle{unsrt}

\bibliography{cas-refs}





\end{document}